\pdfoutput=1
\documentclass[11pt,a4paper]{article}

\usepackage[utf8]{inputenc}
\usepackage[T1]{fontenc}
\usepackage[margin=0.95in]{geometry}
\usepackage{amsmath,amssymb,amsfonts}
\usepackage{booktabs}
\usepackage{graphicx}
\usepackage{xcolor}
\usepackage{float}
\usepackage{caption}
\usepackage{array}
\usepackage{multirow}
\usepackage[hidelinks]{hyperref}
\usepackage{xurl}

\newcommand{\AcredRunMaxWait}{17}
\newcommand{\AutoBaseScore}{88.1}
\newcommand{\AutoCreditLoss}{0.30\%}
\newcommand{\AutoLoopUnwindScore}{82.6}
\newcommand{\CalibrationDate}{2026-10-28}
\newcommand{\CetesSpreadVol}{7.61\%}
\newcommand{\ExcessFullMarks}{5\%}
\newcommand{\McRepetitions}{100}
\newcommand{\McWeightDraws}{20,000}
\newcommand{\OnycBaseScore}{89.6}
\newcommand{\OnycLoopUnwindScore}{70.1}
\newcommand{\RiskExitProbability}{25\%}
\newcommand{\RiskFreeRate}{3.96\%}
\newcommand{\RiskPrice}{0.3}
\newcommand{\ScopeRunMaxWait}{4}
\newcommand{\UstbBaseScore}{70.0}
\newcommand{\NumFunds}{17}
\newcommand{\NumPaidEnough}{12}
\newcommand{\NumRisky}{13}
\newcommand{\NumScenarios}{9}
\newcommand{\OnycLoopedShare}{56\%}
\newcommand{\RankFourLabel}{ONyc (reinsurance)}
\newcommand{\RankFourScore}{78.4}
\newcommand{\RankOneLabel}{USCC (crypto carry)}
\newcommand{\RankOneScore}{84.2}
\newcommand{\RankThreeLabel}{AUTO (auto loans)}
\newcommand{\RankThreeScore}{78.7}
\newcommand{\RankTwoLabel}{nOPAL (card receivables)}
\newcommand{\RankTwoScore}{80.5}
\newcommand{\TopLocalProb}{62\%}

\title{\textbf{Yield, Exit Liquidity and Looping in Tokenised Real-World-Asset Funds: A Stock-Flow Simulation of Seventeen Funds on Solana Lending Venues}}

\author{
    \textbf{Stylianos Kampakis, PhD}\\
    \small TokenLab Quantitative Research $\cdot$ The Tesseract Academy\\
    \small \texttt{stylianos@thetesseractacademy.com}
    \and
    \textbf{Linas Stankevi\v{c}ius}\\
    \small Quant Researcher $\cdot$ The Tesseract Academy
}

\date{October 2026 (fund terms as of \CalibrationDate)}

\begin{document}

\maketitle

\begin{abstract}
\noindent Tokenisation lets investors trade fund shares on a blockchain at any hour, but the loans, receivables and bills inside those funds still take days or months to turn into cash. On Solana, many of these tokens are also posted as collateral and borrowed against, so a single fund can be held partly by leveraged investors who may all need to leave at once. This paper asks what that means for investors: what each fund really pays for its risks, how long investors wait when others rush for the exit, and how much damage an unwinding of leveraged positions can do.

We build the fund universe from the chain itself. Reading every lending reserve on Kamino and every loan on Loopscale through a public Solana endpoint, we identify the real-world-asset tokens these venues accept and add Treasury-bill funds as benchmarks, giving \NumFunds{} funds that span Treasury bills, emerging-market sovereign debt, home-equity and auto loans, card and payments receivables, trade finance, GPU-backed loans, reinsurance, private credit and crypto basis trades. Each fund's terms come from dated public sources; every term we could not document is flagged and tested over a range. We simulate every fund through \NumScenarios{} market conditions, including a run by large investors, a settlement freeze, a credit crisis and an unwinding of looped positions, with \McRepetitions{} randomised paths per condition. Investors are scored on excess return over Treasury bills, speed and cost of exit, capital stability and ready liquidity; sponsor profitability is scored separately, so higher fees can never make a fund look better.

Across conditions, \RankOneLabel{} ranks first (median score \RankOneScore), followed by \RankTwoLabel{} and \RankThreeLabel; the Treasury-bill funds sit in the middle with steady scores of \UstbBaseScore, while gated private-credit funds rank last because investors can be locked in for months when many leave together. Looping matters most where assets are slow to sell: when looped holders unwind, \OnycBaseScore{} falls to \OnycLoopUnwindScore{} for the reinsurance token, whereas the auto-loan token, with almost all of its supply looped but faster-settling assets, loses less. Measured against what their risks require, \NumPaidEnough{} of the \NumRisky{} higher-yielding funds pay enough in our central case. These margins rest on expected credit losses drawn only from our stress scenarios, which are likely understated for consumer and emerging-market credit; calibrating asset-class loss rates is the main next step. The lesson for investors is that putting a fund on-chain changes how its shares move, not how fast its assets do, and that redemption terms and leverage on lending venues deserve as much scrutiny as yield. Results are model outputs under stated assumptions, not forecasts, credit ratings or investment advice.

\vspace{0.6em}
\end{abstract}

\section{Introduction}

Tokenised funds now hold billions of dollars of Treasury bills, consumer and commercial loans, receivables and reinsurance \cite{bis2023blueprint,carapella2023tokenization,mckinsey2024tokenization}. Putting fund shares on a blockchain changes how they are registered, transferred and used as collateral; it does not change how fast the underlying assets can be turned into cash. A fund that offers frequent exits against slow assets performs liquidity transformation, with the run incentives studied since Diamond and Dybvig \cite{diamond1983bank} and documented for open-end funds \cite{chen2010payoff,goldstein2017investor,falato2021fragility}. On-chain, that mismatch meets a second force: many RWA tokens are posted as collateral on lending venues and borrowed against, so part of a fund's investor base is leveraged and can be forced out together.

We take the investor's view across the RWA tokens that Solana's main lending venues actually accept. Our questions are simple: which structures give the best trade-off between extra return, stability and the ability to leave; whether each fund's extra yield fairly pays for its risks; and how much an unwinding of looped positions costs the investors who remain.

The paper makes four contributions. (i) A universe built from on-chain data: the list of funds and each fund's looped share come from Kamino and Loopscale state read through a public Solana RPC, complemented by dated public terms for every fund. (ii) An accrual-basis stock-flow simulation, released in the open-source TokenLab framework \cite{tokenlab2026}, with redemption queues, gates, settlement lags, secondary prices and a looped-holder cohort. (iii) An investor score separated from sponsor economics, reported with Monte Carlo bands and rank probabilities under uncertain weights and scales. (iv) A direct risk-compensation test of whether each fund's extra yield covers the cost of a forced exit and a premium for volatility.

\section{Related Literature}

\paragraph{Runs, gates and swing pricing.} Payoff complementarities make investors in illiquid open-end funds redeem early when others do \cite{chen2010payoff,goldstein2017investor}; money-market funds are exposed to runs as well \cite{schmidt2016runs}. Gates and fees can deter runs but can also trigger pre-emptive ones when a gate is anticipated \cite{cipriani2014gates}. Swing pricing and anti-dilution levies move liquidation costs onto redeeming investors \cite{lewrick2017swing,capponi2020swing,jin2022swing}. Cash buffers trade yield for liquidity \cite{chernenko2016liquidity,zeng2017dynamic,ma2022liquidity}. Our queue-pricing switch speaks directly to this literature: when queued claims are fixed at the request-date NAV, investors who stay bear all later losses, which creates the first-mover advantage that gates are meant to remove.

\paragraph{Stablecoins, tokenised funds and secondary prices.} The secondary price of a redeemable token is anchored by arbitrage through the primary redemption channel \cite{lyons2023stablecoins,ma2023stablecoin}. We price the secondary discount as the carry a buyer forgoes while waiting for redemption plus an explicit illiquidity premium, so it cannot imply riskless returns above the declared required return. Overviews of tokenisation and decentralised finance are in \cite{schar2021defi,bis2023blueprint,carapella2023tokenization}; for auditing token economies against explicit criteria, which this paper extends to tokenised funds, see \cite{kampakis2022auditing,kampakis2023checklist}.

\paragraph{Composite indicators.} Weighted scorecards inherit their conclusions from weights and normalisations \cite{oecd2008handbook,saisana2005uncertainty}. We therefore report rank probabilities under perturbed weights and scales and compute the normalisation at which the leading structure would change.

\section{Model}

The model is implemented as the \texttt{TokenisedProductEconomy} module of TokenLab, an open-source Python framework for simulating token economies \cite{tokenlab2026}; the configuration, tests and the script that regenerates every result are part of the same repository. Time is monthly, $t = 1,\dots,T$ with $T = 36$ and $m = 12$ periods per year.

\subsection{Assets, liabilities and NAV}
Gross assets are invested assets $A_t$, cash $C_t$ and receivables $R_t$ from asset sales still settling:
\begin{equation}
V_t = A_t + C_t + R_t .
\end{equation}
A sale of gross amount $G$ incurs a permanent haircut $\eta G$ and settles after a lag of $\lambda$ periods, during which the net proceeds $(1-\eta)G$ sit in $R_t$. Liabilities are drawn facility principal $F_t$, accrued but unpaid fees and expenses $P_t$, and, under request-date pricing only, fixed redemption claims $Q^{\mathrm{fix}}_t$. Net asset value and NAV per share are
\begin{equation}
\mathrm{NAV}_t = V_t - F_t - P_t - Q^{\mathrm{fix}}_t, \qquad p_t = \frac{\mathrm{NAV}_t}{N_t + E_t},
\end{equation}
where $N_t$ are active shares and $E_t$ are shares escrowed in the redemption queue under payment-date pricing.

\subsection{Accrual accounting and conservation}
Each period the fund accrues income on invested assets, valuation changes, portfolio expenses, financing costs and fees. Any amount that cash cannot cover is added to $P_t$ and paid first when cash arrives. Writing $\Phi_t$ for fees and expenses charged to NAV, $L_t$ for haircut losses, $D_t$ for cash distributions, $S_t$ for subscriptions, $W_t$ for claim write-downs and $X_t$ for redemption outflows (cash paid under payment-date pricing, new fixed claims under request-date pricing), the model checks every period that
\begin{equation}
\mathrm{NAV}_t = \mathrm{NAV}_{t-1} + I_t + \Delta^{\mathrm{val}}_t - \Phi_t - L_t - D_t + S_t - X_t + W_t ,
\end{equation}
together with cash, payables, facility and token-supply identities. If liabilities exceed assets, fixed claims, then payables, then facility principal are written down instead of letting NAV turn negative. Across all runs reported here the identities hold to within $10^{-6}$.

\subsection{Redemption queue}
Redemption requests join a first-in-first-out queue and are paid subject to available cash and an optional gate $g$, a share of investor equity $V_t - F_t - P_t$ per period. Under \emph{payment-date pricing}, tendered shares remain in the fund, keep earning, share later gains and losses, and are redeemed at $p_t(1-\phi)$ on each payment date, where $\phi$ is the exit fee. Under \emph{request-date pricing} the shares become a fixed claim at the request-date NAV. A share $\alpha$ of each exit fee is paid to the sponsor and $1-\alpha$ is retained by the fund.

\subsection{Executable prices}
The primary exit price is $p_t(1-\phi)$. Let $w_t$ be the expected wait to clear the queue: queue value divided by the liquidity that can reach investors each period (cash, undrawn facility, receivables due, recent subscriptions and assets sold over the settlement lag), capped by the gate, and at least $\lambda$ periods when near-term sources cannot cover the queue. With required return $r^{\mathrm{req}}$ for a secondary buyer, holding yield $y_t$ that the position keeps earning while queued, and illiquidity premium $\pi$, the secondary price is
\begin{equation}
p^{\mathrm{sec}}_t = p_t (1-\phi)\left(1 - \min\!\left\{\bar d,\; 1 - e^{-(r^{\mathrm{req}} - y_t)\, w_t / m} + \pi\,(1 - e^{-w_t})\right\}\right).
\end{equation}
The discount is zero without a queue and continuous in it, and buying at $p^{\mathrm{sec}}_t$ and redeeming through the queue cannot earn more than $r^{\mathrm{req}}$ plus $\pi$.

\subsection{Investor returns}
We report three returns. The \emph{per-unit time-weighted return} chains NAV per share and distributions per share $d_t$:
\begin{equation}
R^{\mathrm{TWR}} = \left(\prod_{t=1}^{T} \frac{p_t + d_t}{p_{t-1}}\right)^{m/T} - 1 .
\end{equation}
The \emph{money-weighted return} is the annualised internal rate of return of the whole investor base: initial capital and subscriptions in, cash distributions and redemption payments out, ending investor equity as terminal value. The \emph{forced-exit return} is that of a unit held from inception and sold at the secondary price in the month with the largest discount to NAV.

\subsection{Sponsor economics}
Sponsor revenue is a NAV-based fee $f$, an income-share fee $\sigma$ (a share of gross interest), a performance fee $\kappa$ above hurdle $h$ charged only while the per-unit total-return index is at its high-water mark, and the sponsor share of exit fees. With invested share $1-\theta$ of AUM, gross yield $y$, portfolio expenses $c$, annual redemption turnover $\tau$, variable costs $v$ and fixed costs $K$ (including any token-reward budget), break-even AUM is
\begin{equation}
\mathrm{AUM}^{\mathrm{BE}} = \frac{K}{f + \sigma y(1-\theta) + \kappa\max\{0,\, y(1-\theta)(1-\sigma) - c - f - h\} + \tau\phi\alpha - v},
\end{equation}
undefined when the denominator is not positive.

\subsection{Looped holders}
On Solana lending venues many RWA tokens are posted as collateral to borrow against and re-buy the same token (``looping''). We read every Kamino lending reserve and every Loopscale loan from the chain and measure, for each fund, the share of its total AUM posted as Kamino collateral. That share becomes a separate investor cohort whose redemptions react strongly to yield shortfalls, drawdowns and queues; the other cohorts are scaled to fill the rest. A dedicated scenario lets these holders unwind (60\% of their position in Month 12 and 20\% in Month 13) with everything else as in the baseline, so the scenario isolates the effect of looping.

\section{Scoring}

\subsection{Investor score}
For each simulated path the investor score is a weighted mean of four pillars, each continuous in its input:
\begin{align}
S^{\mathrm{yield}} &= 100\,\mathrm{clip}_{[0,1]}\!\big((R^{\mathrm{TWR}} + y^{\mathrm{reward}} - r_f)/s_y\big), &
S^{\mathrm{exit}} &= 50\,e^{-\bar w / s_w} + 50\,e^{-\delta^{\max}/s_\delta},\\
S^{\mathrm{stab}} &= 100\,e^{-\mathrm{DD}^{\max}/s_{D}}, &
S^{\mathrm{res}} &= 100\,(1 - e^{-\ell^{\min}/s_\ell}),
\end{align}
where $r_f$ is the Treasury-bill rate (\RiskFreeRate{} at calibration), $\bar w$ is the dollar-weighted wait to payment, $\delta^{\max}$ the largest immediate-exit discount to NAV including exit fees, $\mathrm{DD}^{\max}$ the maximum drawdown of the per-unit total-return index, and $\ell^{\min}$ the minimum same-period liquidity coverage: cash, undrawn facility, receivables due next period and assets that settle within the period, relative to investor equity. Default scales are $s_y = \ExcessFullMarks$, $s_w = 2$ months, $s_\delta = 4\%$, $s_D = 5\%$ and $s_\ell = 10\%$; default weights are 30\%, 30\%, 20\% and 20\%. Because sponsor revenue enters only through investor outcomes, raising any fee paid to the sponsor cannot raise the score. An exit levy retained by the fund is different: it transfers value from leaving to remaining holders and can raise the score of a unit that stays.

Scores are reported as numbers in neutral bands (80--100, 65--80, 50--65, 0--50). They are not credit ratings and should not be read as such; for example, BUIDL carries a Moody's Aaa-mf money-market fund assessment \cite{securitize2026tempo}, which measures something different.

\subsection{Sponsor viability}
Sponsor viability is reported separately as $50 + 50\log_{10}(\mathrm{AUM}^{\mathrm{ref}}/\mathrm{AUM}^{\mathrm{BE}})$, clipped to $[0,100]$, where $\mathrm{AUM}^{\mathrm{ref}}$ is the fund's documented AUM.

\subsection{Across scenarios and under uncertainty}
The across-scenario investor score is a probability-weighted mean of scenario scores (weights in the bundle; an assumption). Each Monte Carlo repetition draws one yield shock, one inflow multiplier and one withdrawal-shock multiplier shared by all three funds (common random numbers), plus path noise in yields, marks and redemptions; the T-bill fund has no mark-to-market noise, consistent with its stable \$1.00 NAV. We report P10/P50/P90 and the probability that each fund ranks first under (a) published weights, (b) weights and scale constants perturbed locally (Dirichlet weights, scales $\times[\tfrac12,2]$) and (c) any weights and broad scale ranges (uniform Dirichlet, scales $\times[\tfrac14,4]$), using \McWeightDraws{} draws.

\subsection{Is the extra yield enough?}
The investor score ranks funds; it does not say whether a fund's extra yield fairly pays for its risks. We therefore price those risks directly. On every Monte Carlo path and scenario we record the fund's per-unit return in excess of that scenario's own Treasury-bill rate, the largest discount to NAV at which an investor could have sold immediately, and, by re-running the same path without the scenario's credit write-downs, the return lost to credit losses. Weighting paths by scenario probability gives the \emph{spread paid} (expected excess return, already net of credit losses), the \emph{expected credit loss}, the \emph{forced-exit cost} (one sale at the worst discount, spread over the three-year holding period) and the \emph{volatility} of the excess return. The spread an investor should require is
\begin{equation}
s^{\mathrm{req}} = q \cdot \text{forced-exit cost} + \lambda \cdot \text{volatility},
\end{equation}
where $q$ is the chance the investor must exit at the worst moment and $\lambda$ is the extra return demanded per unit of volatility (a Sharpe-style price of risk). Expected credit losses need no separate term because the spread paid is already net of them. Neither $q$ nor $\lambda$ is observable, so we report a grid ($q \in \{10\%, 25\%, 50\%\}$, $\lambda \in \{0.2, 0.3, 0.5\}$) around a central case of $q = \RiskExitProbability$ and $\lambda = \RiskPrice$. A fund is \emph{paid enough} when the spread paid exceeds $s^{\mathrm{req}}$.

\section{Calibration}

The universe comes from on-chain data read on \CalibrationDate. We decoded every reserve of the Kamino Lend program and every loan account of the Loopscale program, resolved token names and issuers from on-chain metadata, \cite{kamino2026,loopscale2026} and kept the tokens backed by real-world assets (excluding stablecoins, liquid-staking tokens, gold and tokenised equities). To these we add Treasury-bill funds as benchmarks (BUIDL, USDY and USTB) and HLSCOPE as an evergreen private-credit comparison. Table~\ref{tab:calibration} summarises each fund. Terms come from dated public sources, mostly issuer pages and rwa.xyz \cite{rwaxyz2026}, recorded per parameter in the bundle (\texttt{calibration\_provenance.csv}); the last column counts the parameters we had to assume, each of which is swept in Section~\ref{sec:sensitivity}. Smaller issuers publish less, so their assumption counts are higher.

\begin{table}[H]
\centering
\caption{The \NumFunds{} funds (terms as of \CalibrationDate). Looped = share of AUM posted as Kamino collateral (on-chain). Assumed = flagged assumptions out of applicable parameters.}
\label{tab:calibration}
\scriptsize
\resizebox{\textwidth}{!}{\begin{tabular}{@{}>{\raggedright\arraybackslash}p{3.2cm}>{\raggedright\arraybackslash}p{3.6cm}rrlrrr@{}}
\toprule
\textbf{Fund} & \textbf{Assets} & \textbf{Gross yield} & \textbf{Fee} & \textbf{Exit terms} & \textbf{Looped} & \textbf{AUM} & \textbf{Assumed} \\
\midrule
BUIDL (T-bills) & Cash, US Treasury bills and repurchase agreements; stable \$1.00 NAV & 3.96\% & 0.26\% & no gate; lag 0 mo & 0\% & \$2,160.0M & 7/22 \\
syrupUSDC (secured lending) & Fixed-rate, open-term, overcollateralised loans to crypto-native institutions (collateral mostly BTC) & 6.07\% & 15.0\% of income & no gate; lag 1 mo & 6\% & \$958.8M & 6/21 \\
HLSCOPE (private credit) & Senior secured, floating-rate private loans (multi-manager), with fund-level leverage & 6.58\% & 0.50\% & gate 5.0\%/mo; lag 2 mo & 0\% & \$4.2M & 13/21 \\
USTB (T-bills) & US Treasury bills & 3.88\% & 0.15\% & no gate; lag 0 mo & 0\% & \$504.0M & 9/21 \\
USDY (T-bills) & US Treasury bills and bank deposits & 4.18\% & 0.50\% & no gate; lag 0 mo & 0\% & \$2,380.0M & 10/21 \\
wYLDS (T-bill note) & US Treasury bills and repo (SEC-registered face-amount certificate) & 3.96\% & 0.50\% & no gate; lag 0 mo & 0\% & \$485.0M & 12/22 \\
CETES (MXN T-bills) & Mexican government T-bills (peso; USD value carries FX risk) & 6.10\% & 0.50\% & no gate; lag 0 mo & 0\% & \$4.3M & 13/21 \\
ACRED (private credit) & Diversified private credit & 8.50\% & 0.50\% & gate 1.7\%/mo; lag 3 mo & 0\% & \$95.0M & 15/21 \\
PRIME (HELOCs) & Home-equity lines of credit (HELOCs) & 6.50\% & 0.50\% & no gate; lag 1 mo & 15\% & \$579.0M & 13/21 \\
AUTO (auto loans) & Near-prime auto loans & 10.20\% & 0.50\% & no gate; lag 1 mo & 95\% & \$103.0M & 14/21 \\
ONyc (reinsurance) & Property and casualty reinsurance & 13.62\% & 0.50\% & no gate; lag 3 mo & 56\% & \$301.0M & 14/23 \\
reUSD (reinsurance senior) & Reinsurance, senior tranche (about \$77M first-loss equity below) & 6.96\% & 0.50\% & no gate; lag 3 mo & 3\% & \$364.0M & 14/22 \\
PST (payments credit) & Short-duration payments receivables & 8.20\% & 0.50\% & no gate; lag 1 mo & 7\% & \$400.0M & 14/21 \\
oTFY (trade finance) & Trade finance receivables & 11.00\% & 1.00\% & gate 33.0\%/mo; lag 1 mo & 24\% & \$29.7M & 14/22 \\
nOPAL (card receivables) & Brazilian credit-card receivables & 10.50\% & 0.50\% & no gate; lag 1 mo & 8\% & \$117.0M & 14/21 \\
sUSDai (GPU loans) & Loans secured by GPUs & 10.50\% & 0.50\% & no gate; lag 1 mo & 0\% & n/a & 15/21 \\
USCC (crypto carry) & Crypto cash-and-carry (basis) with T-bills & 8.05\% & 0.75\% & no gate; lag 0 mo & 0\% & \$110.0M & 13/21 \\
\bottomrule
\end{tabular}}
\end{table}

Investor behaviour, stress shocks and scenario probabilities are synthetic. Credit write-downs in the stress scenarios are scaled for each fund by an assumed sensitivity of its asset class (zero for Treasury bills, low for senior reinsurance and payments credit, higher for auto, card and GPU-backed loans and for reinsurance); the peso T-bill fund instead faces currency shocks, and the crypto basis fund faces funding-rate collapses and an exchange counterparty loss. These sensitivities are among the most consequential assumptions in the study.

\section{Results}

\subsection{Scenario outcomes}
\begin{figure}[H]
\centering
\includegraphics[width=\textwidth]{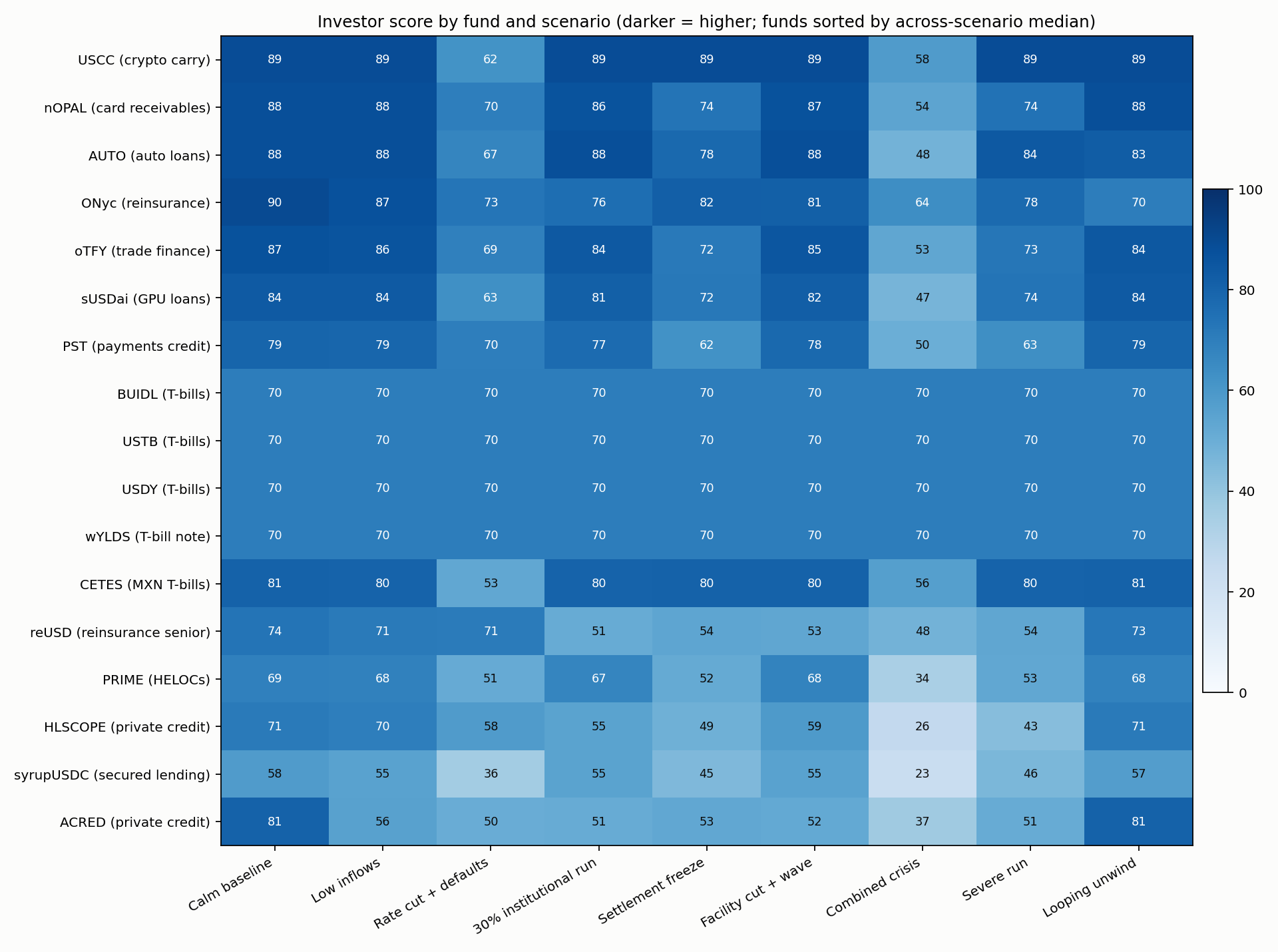}
\caption{Investor score by fund and scenario; funds sorted by across-scenario median.}
\label{fig:heatmap}
\end{figure}

Figure~\ref{fig:heatmap} and Table~\ref{tab:matrix} show every fund's investor score in every scenario. The Treasury-bill funds score a steady \UstbBaseScore{} everywhere: they earn about the Treasury-bill rate after fees and never make investors wait. Higher-yielding funds score more in calm markets and less in stress, by amounts that depend on how quickly their assets settle and how their redemption terms work. Funds with quarterly or gated redemptions are hurt most when many investors leave together: ACRED's investors wait up to \AcredRunMaxWait{} months in the 30\% institutional run, and HLSCOPE's up to \ScopeRunMaxWait.

\begin{table}[H]
\centering
\caption{Investor score by fund and scenario, and the across-scenario Monte Carlo median.}
\label{tab:matrix}
\small
\resizebox{\textwidth}{!}{\begin{tabular}{@{}lrrrrrrrrrr@{}}
\toprule
\textbf{Fund} & \rotatebox{70}{Calm baseline} & \rotatebox{70}{Low inflows} & \rotatebox{70}{Rate cut + defaults} & \rotatebox{70}{30\% institutional run} & \rotatebox{70}{Settlement freeze} & \rotatebox{70}{Facility cut + wave} & \rotatebox{70}{Combined crisis} & \rotatebox{70}{Severe run} & \rotatebox{70}{Looping unwind} & \rotatebox{70}{\textbf{Across (P50)}} \\
\midrule
USCC (crypto carry) & 89 & 89 & 62 & 89 & 89 & 89 & 58 & 89 & 89 & \textbf{84.2} \\
nOPAL (card receivables) & 88 & 88 & 70 & 86 & 74 & 87 & 54 & 74 & 88 & \textbf{80.5} \\
AUTO (auto loans) & 88 & 88 & 67 & 88 & 78 & 88 & 48 & 84 & 83 & \textbf{78.7} \\
ONyc (reinsurance) & 90 & 87 & 73 & 76 & 82 & 81 & 64 & 78 & 70 & \textbf{78.4} \\
oTFY (trade finance) & 87 & 86 & 69 & 84 & 72 & 85 & 53 & 73 & 84 & \textbf{76.6} \\
sUSDai (GPU loans) & 84 & 84 & 63 & 81 & 72 & 82 & 47 & 74 & 84 & \textbf{75.7} \\
PST (payments credit) & 79 & 79 & 70 & 77 & 62 & 78 & 50 & 63 & 79 & \textbf{71.4} \\
BUIDL (T-bills) & 70 & 70 & 70 & 70 & 70 & 70 & 70 & 70 & 70 & \textbf{70.0} \\
USTB (T-bills) & 70 & 70 & 70 & 70 & 70 & 70 & 70 & 70 & 70 & \textbf{70.0} \\
USDY (T-bills) & 70 & 70 & 70 & 70 & 70 & 70 & 70 & 70 & 70 & \textbf{70.0} \\
wYLDS (T-bill note) & 70 & 70 & 70 & 70 & 70 & 70 & 70 & 70 & 70 & \textbf{70.0} \\
CETES (MXN T-bills) & 81 & 80 & 53 & 80 & 80 & 80 & 56 & 80 & 81 & \textbf{63.1} \\
reUSD (reinsurance senior) & 74 & 71 & 71 & 51 & 54 & 53 & 48 & 54 & 73 & \textbf{61.2} \\
PRIME (HELOCs) & 69 & 68 & 51 & 67 & 52 & 68 & 34 & 53 & 68 & \textbf{59.7} \\
HLSCOPE (private credit) & 71 & 70 & 58 & 55 & 49 & 59 & 26 & 43 & 71 & \textbf{57.5} \\
syrupUSDC (secured lending) & 58 & 55 & 36 & 55 & 45 & 55 & 23 & 46 & 57 & \textbf{46.7} \\
ACRED (private credit) & 81 & 56 & 50 & 51 & 53 & 52 & 37 & 51 & 81 & \textbf{45.0} \\
\bottomrule
\end{tabular}}
\end{table}

\subsection{When large investors leave}
\begin{figure}[H]
\centering
\includegraphics[width=\textwidth]{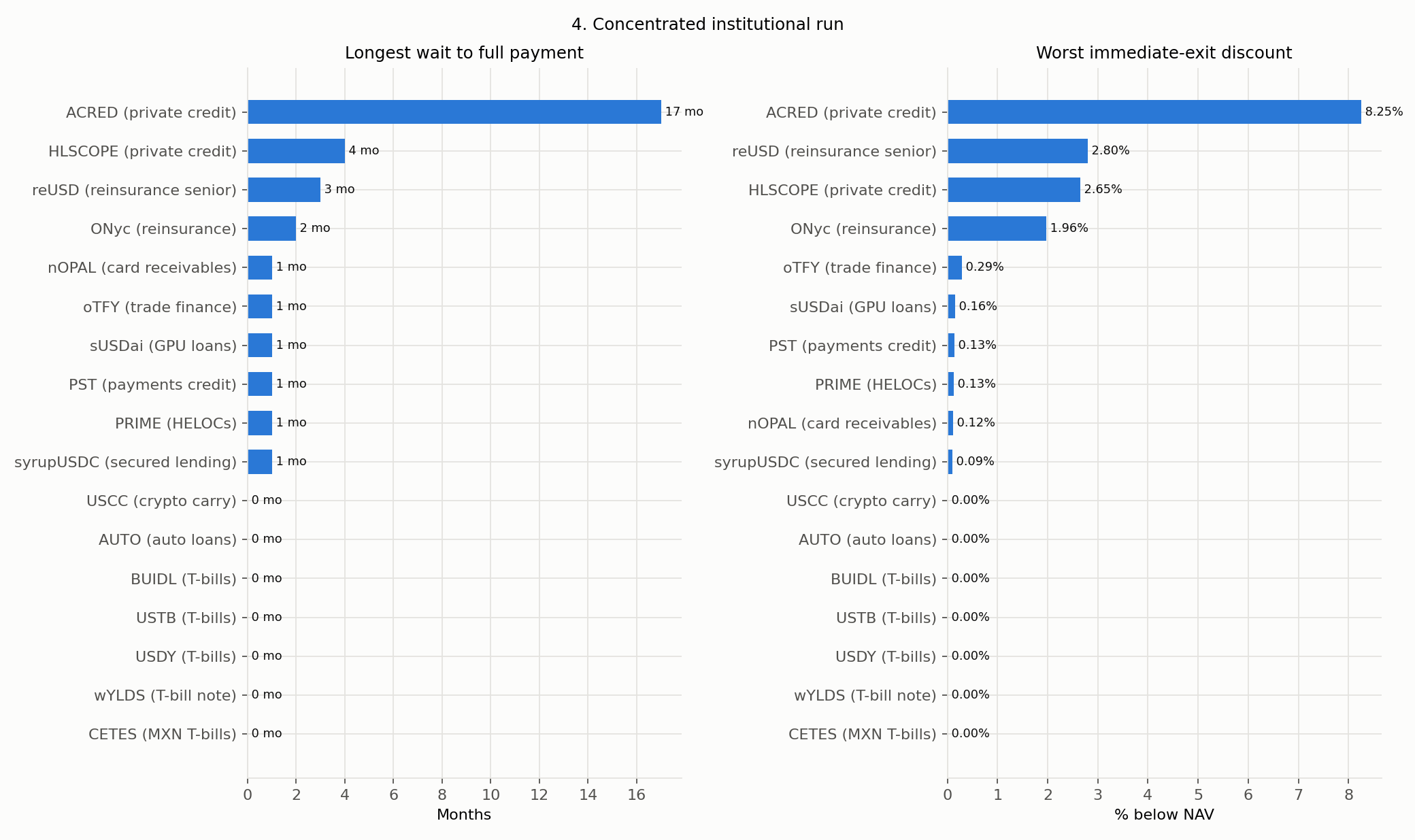}
\caption{30\% institutional run: longest wait to full payment (left) and worst immediate-exit discount to NAV (right).}
\label{fig:run}
\end{figure}

Figure~\ref{fig:run} shows the longest wait and the worst immediate-exit discount in the 30\% institutional run. Instant and daily structures pay within the month; structures whose assets take months to sell, or whose redemptions are gated, build queues, and the price of leaving immediately rises with the expected wait.

\subsection{Returns}
\begin{figure}[H]
\centering
\includegraphics[width=0.9\textwidth]{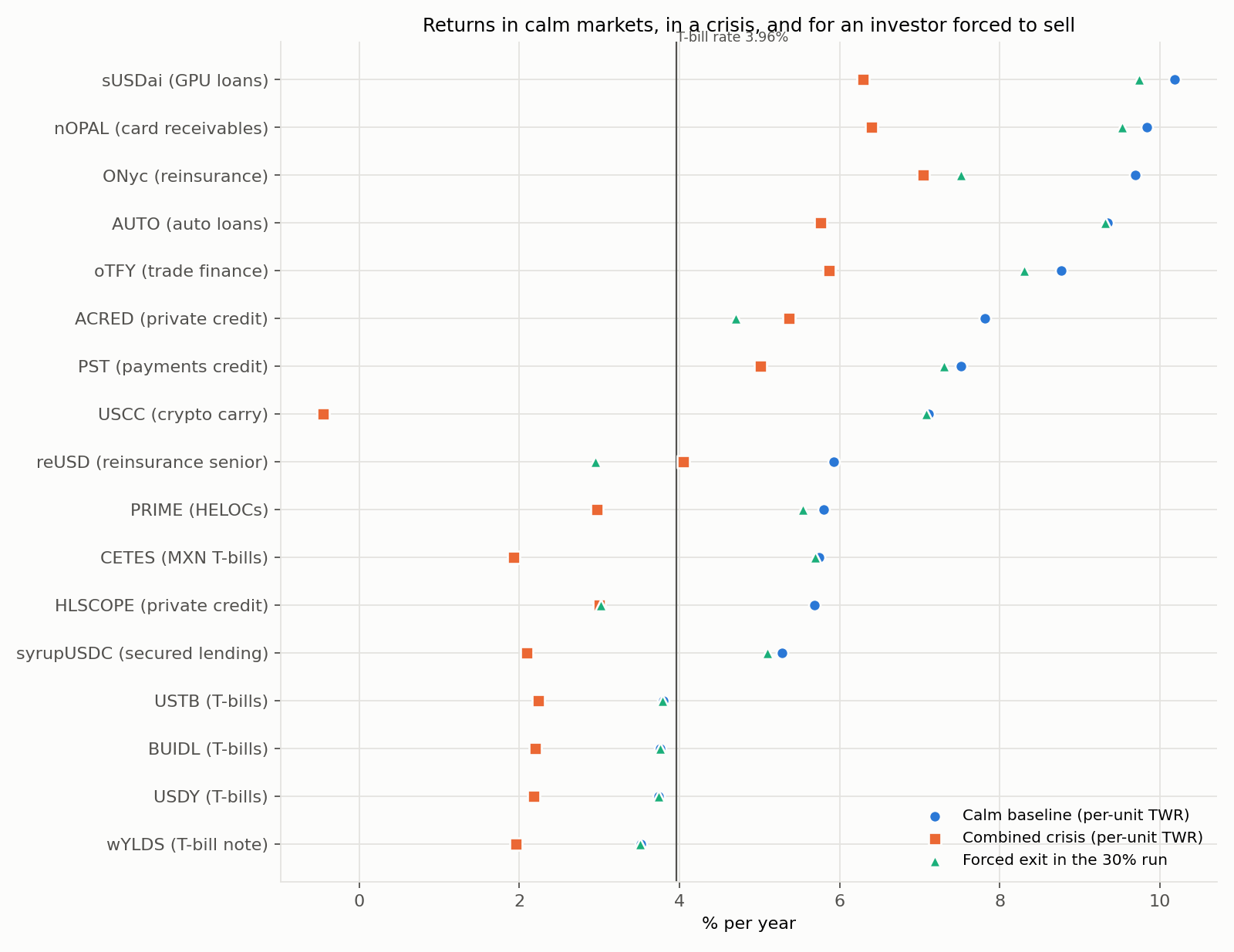}
\caption{Per-unit TWR in calm markets and in the combined crisis, and the forced-exit return in the 30\% run.}
\label{fig:returns}
\end{figure}

Figure~\ref{fig:returns} compares each fund's per-unit return in calm markets and in the combined crisis with the return of an investor forced to sell at the worst moment of the run. The gap between the calm and crisis markers is each fund's exposure to rate cuts and credit losses; the gap to the forced-exit marker is the cost of illiquidity.

\subsection{Rankings under uncertainty}
\begin{figure}[H]
\centering
\includegraphics[width=\textwidth]{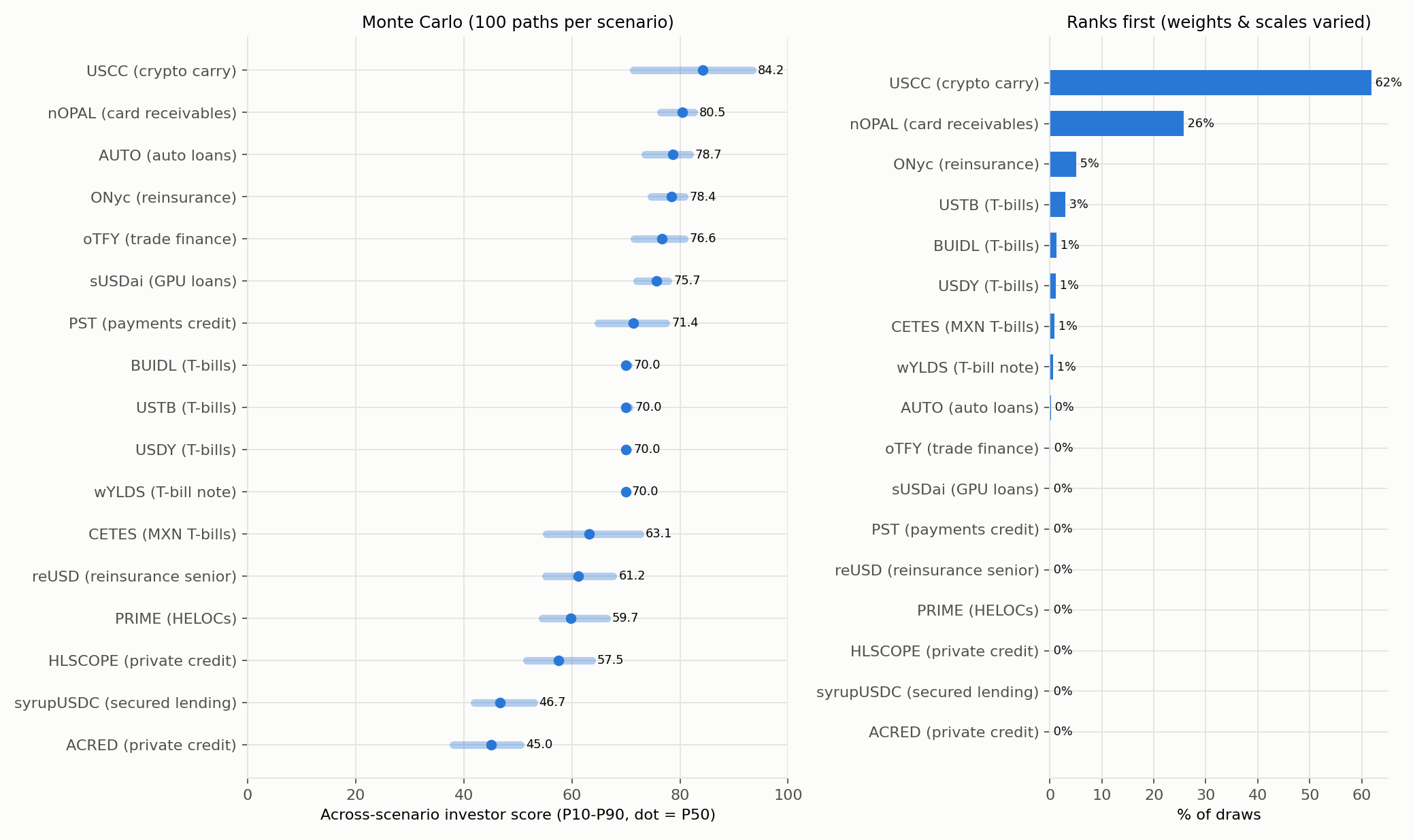}
\caption{Across-scenario investor score (P10--P90, dot = median) and probability of ranking first.}
\label{fig:mc}
\end{figure}

Table~\ref{tab:mc} and Figure~\ref{fig:mc} report the across-scenario investor score over \McRepetitions{} Monte Carlo paths per scenario. \RankOneLabel{} has the highest median (\RankOneScore) and ranks first in \TopLocalProb{} of draws when score weights and scales are varied; its lead comes from a high recent yield that is itself volatile, and it falls sharply in the crypto stress scenarios. The next places go to \RankTwoLabel{} (\RankTwoScore), \RankThreeLabel{} (\RankThreeScore) and \RankFourLabel{} (\RankFourScore).

\begin{table}[H]
\centering
\caption{Across-scenario investor score and probability of ranking first.}
\label{tab:mc}
\small
\resizebox{\textwidth}{!}{\begin{tabular}{@{}lccccc@{}}
\toprule
\textbf{Fund} & \textbf{Across-scenario score} & \textbf{Worst scenario} & \multicolumn{3}{c}{\textbf{P(ranks first)}} \\
 & \textbf{P10 / P50 / P90} & \textbf{P10 / P50 / P90} & \textbf{Published} & \textbf{Weights \& scales $\pm$} & \textbf{Any} \\
\midrule
BUIDL (T-bills) & 70.0 / \textbf{70.0} / 70.5 & 70.0 / 70.0 / 70.0 & 0\% & 1\% & 7\% \\
syrupUSDC (secured lending) & 41.9 / \textbf{46.7} / 52.9 & 19.7 / 21.6 / 27.7 & 0\% & 0\% & 0\% \\
HLSCOPE (private credit) & 51.6 / \textbf{57.5} / 63.7 & 16.3 / 23.9 / 32.5 & 0\% & 0\% & 0\% \\
USTB (T-bills) & 70.0 / \textbf{70.0} / 70.6 & 70.0 / 70.0 / 70.0 & 0\% & 3\% & 22\% \\
USDY (T-bills) & 70.0 / \textbf{70.0} / 70.4 & 70.0 / 70.0 / 70.0 & 0\% & 1\% & 6\% \\
wYLDS (T-bill note) & 70.0 / \textbf{70.0} / 70.0 & 69.9 / 70.0 / 70.0 & 0\% & 1\% & 4\% \\
CETES (MXN T-bills) & 55.2 / \textbf{63.1} / 72.6 & 50.0 / 50.1 / 50.2 & 0\% & 1\% & 3\% \\
ACRED (private credit) & 38.1 / \textbf{45.0} / 50.5 & 21.2 / 29.2 / 37.7 & 0\% & 0\% & 0\% \\
PRIME (HELOCs) & 54.5 / \textbf{59.7} / 66.4 & 26.5 / 33.1 / 40.7 & 0\% & 0\% & 0\% \\
AUTO (auto loans) & 73.6 / \textbf{78.7} / 81.8 & 32.8 / 42.8 / 52.2 & 0\% & 0\% & 0\% \\
ONyc (reinsurance) & 74.7 / \textbf{78.4} / 80.8 & 51.5 / 59.9 / 65.4 & 3\% & 5\% & 7\% \\
reUSD (reinsurance senior) & 55.1 / \textbf{61.2} / 67.7 & 35.6 / 41.4 / 50.0 & 0\% & 0\% & 0\% \\
PST (payments credit) & 64.9 / \textbf{71.4} / 77.5 & 36.2 / 46.4 / 55.4 & 0\% & 0\% & 1\% \\
oTFY (trade finance) & 71.5 / \textbf{76.6} / 80.8 & 37.5 / 48.1 / 57.4 & 0\% & 0\% & 0\% \\
nOPAL (card receivables) & 76.4 / \textbf{80.5} / 82.6 & 40.2 / 51.9 / 59.5 & 27\% & 26\% & 8\% \\
sUSDai (GPU loans) & 72.0 / \textbf{75.7} / 77.8 & 32.1 / 42.9 / 51.6 & 0\% & 0\% & 1\% \\
USCC (crypto carry) & 71.4 / \textbf{84.2} / 93.4 & 55.2 / 58.0 / 71.7 & 70\% & 62\% & 42\% \\
\bottomrule
\end{tabular}}
\end{table}

\subsection{Looping}
\begin{figure}[H]
\centering
\includegraphics[width=0.85\textwidth]{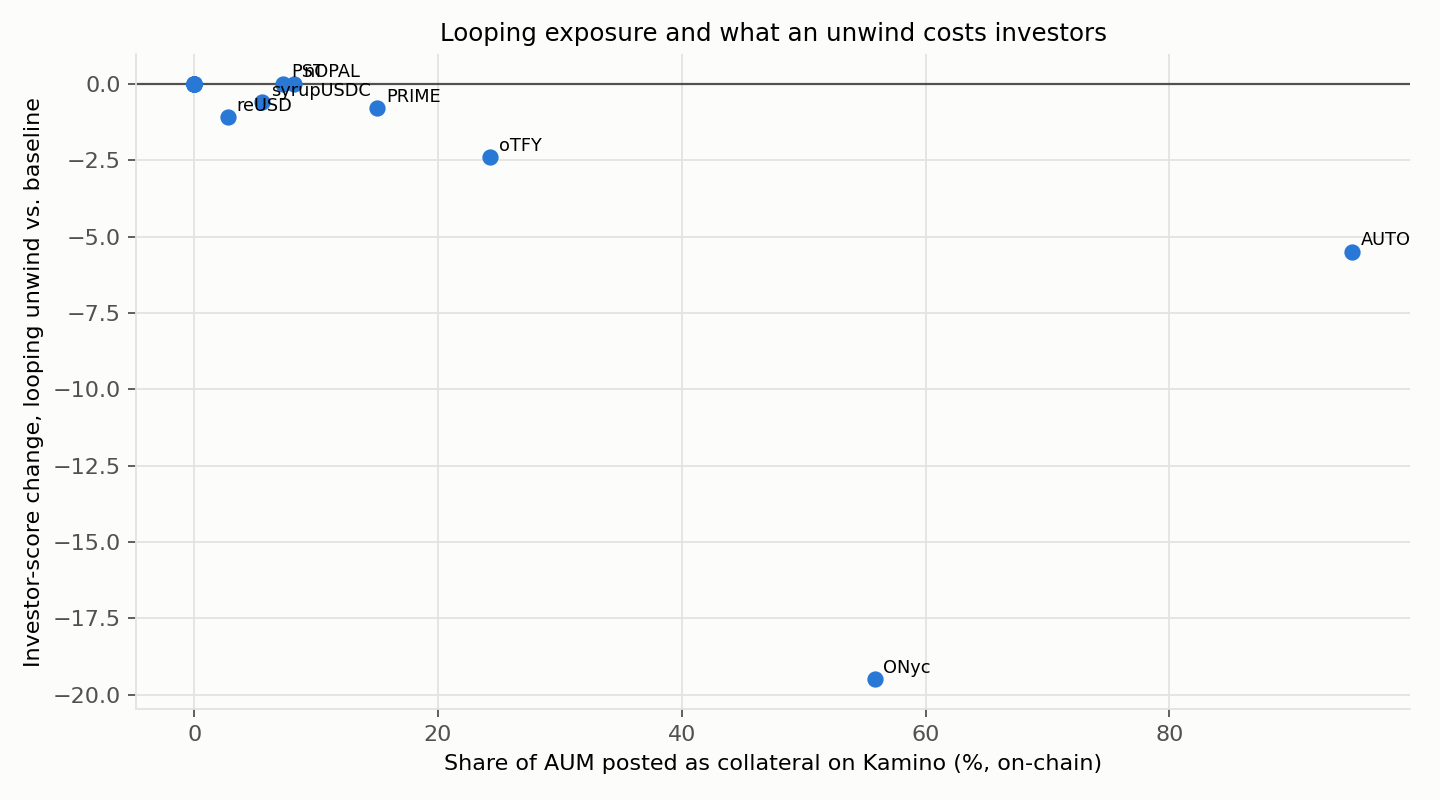}
\caption{Looped share of AUM (on-chain) against the investor-score change in the looping unwind.}
\label{fig:loop}
\end{figure}

Figure~\ref{fig:loop} plots each fund's looped share of AUM against the change in its investor score when looped holders unwind. The damage depends on the looped share and on how quickly the fund can pay: the reinsurance token, with \OnycLoopedShare{} of its AUM looped and slow-settling collateral, falls from \OnycBaseScore{} to \OnycLoopUnwindScore, while the auto-loan token, almost entirely looped but with assets that settle within a month, falls only from \AutoBaseScore{} to \AutoLoopUnwindScore. Funds without looped holders are unaffected by construction. The model does not include liquidation cascades through thin DEX pools, so these figures are a lower bound on the cost of an unwind.

\subsection{Is the extra yield enough?}
\begin{figure}[H]
\centering
\includegraphics[width=0.9\textwidth]{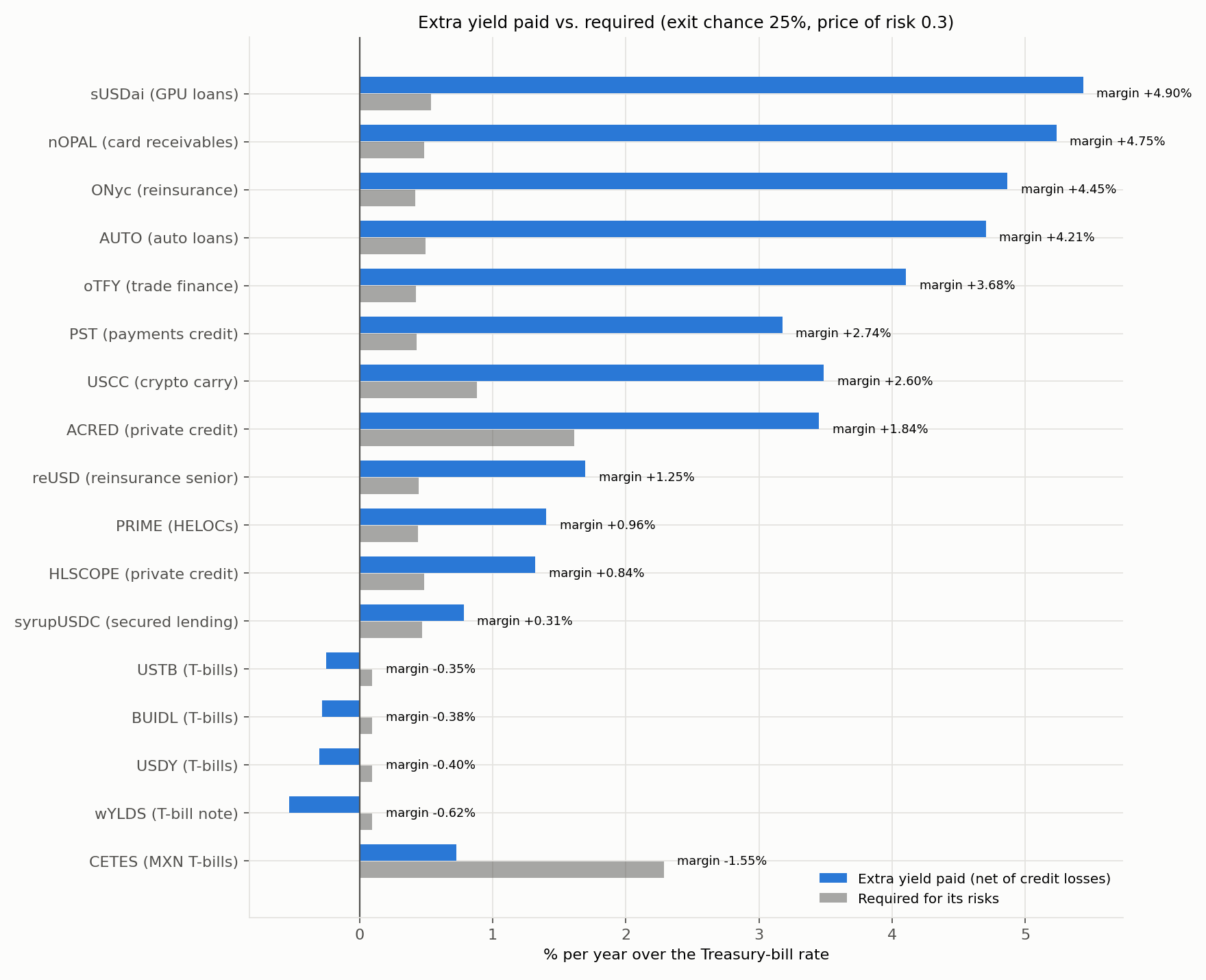}
\caption{Extra yield paid versus the spread its risks require, sorted by margin.}
\label{fig:risk}
\end{figure}

Table~\ref{tab:risk} and Figure~\ref{fig:risk} compare what each fund pays over Treasury bills with what its risks require in the central case (exit chance \RiskExitProbability, price of risk \RiskPrice); Table~\ref{tab:riskgrid} repeats the margin across the assumption grid. \NumPaidEnough{} funds pay at least what their risks require. The peso T-bill fund does not: its currency swings (volatility \CetesSpreadVol) far outweigh its extra yield. The Treasury-bill funds' small shortfalls are their fees.

The large positive margins of the consumer, receivables and GPU-loan funds should be read with care. Their expected credit losses here come only from write-downs in our stress scenarios, weighted by scenario probability, and are small (for example \AutoCreditLoss{} a year for the auto-loan token). Historical loss rates for these asset classes are typically higher, and a market that pays 9--10\% for them is pricing in more loss than our scenarios contain. Calibrating each fund's baseline loss rate to published asset-class data is the main extension we plan; we expect it to shrink these margins substantially and possibly reorder the ranking.

\begin{table}[H]
\centering
\caption{Extra yield paid versus required (per year; central case). Paid is net of the scenarios' credit losses; margin = paid $-$ required.}
\label{tab:risk}
\small
\resizebox{\textwidth}{!}{\begin{tabular}{@{}lrrrrrrr@{}}
\toprule
\textbf{Fund} & \textbf{Paid} & \textbf{Credit loss} & \textbf{Exit cost} & \textbf{Volatility} & \textbf{Worst 10\%} & \textbf{Required} & \textbf{Margin} \\
\midrule
BUIDL (T-bills) & -0.28\% & 0.00\% & 0.00\% & 0.31\% & -0.82\% & 0.09\% & \textbf{-0.38\%} \\
syrupUSDC (secured lending) & 0.78\% & 0.30\% & 0.14\% & 1.44\% & -1.75\% & 0.47\% & \textbf{0.31\%} \\
HLSCOPE (private credit) & 1.32\% & 0.16\% & 0.43\% & 1.25\% & -0.82\% & 0.48\% & \textbf{0.84\%} \\
USTB (T-bills) & -0.25\% & 0.00\% & 0.00\% & 0.31\% & -0.79\% & 0.09\% & \textbf{-0.35\%} \\
USDY (T-bills) & -0.31\% & 0.00\% & 0.00\% & 0.31\% & -0.85\% & 0.09\% & \textbf{-0.40\%} \\
wYLDS (T-bill note) & -0.53\% & 0.00\% & 0.00\% & 0.31\% & -1.07\% & 0.09\% & \textbf{-0.62\%} \\
CETES (MXN T-bills) & 0.73\% & 0.50\% & 0.00\% & 7.61\% & -11.83\% & 2.28\% & \textbf{-1.55\%} \\
ACRED (private credit) & 3.45\% & 0.17\% & 4.83\% & 1.34\% & 1.15\% & 1.61\% & \textbf{1.84\%} \\
PRIME (HELOCs) & 1.40\% & 0.21\% & 0.17\% & 1.33\% & -0.88\% & 0.44\% & \textbf{0.96\%} \\
AUTO (auto loans) & 4.70\% & 0.30\% & 0.15\% & 1.52\% & 1.92\% & 0.49\% & \textbf{4.21\%} \\
ONyc (reinsurance) & 4.87\% & 0.26\% & 0.29\% & 1.15\% & 2.82\% & 0.42\% & \textbf{4.45\%} \\
reUSD (reinsurance senior) & 1.70\% & 0.04\% & 0.35\% & 1.18\% & -0.31\% & 0.44\% & \textbf{1.25\%} \\
PST (payments credit) & 3.17\% & 0.12\% & 0.15\% & 1.31\% & 0.93\% & 0.43\% & \textbf{2.74\%} \\
oTFY (trade finance) & 4.10\% & 0.23\% & 0.15\% & 1.29\% & 1.84\% & 0.43\% & \textbf{3.68\%} \\
nOPAL (card receivables) & 5.23\% & 0.30\% & 0.13\% & 1.51\% & 2.47\% & 0.49\% & \textbf{4.75\%} \\
sUSDai (GPU loans) & 5.44\% & 0.35\% & 0.17\% & 1.65\% & 2.30\% & 0.54\% & \textbf{4.90\%} \\
USCC (crypto carry) & 3.49\% & 0.21\% & 0.00\% & 2.94\% & -1.29\% & 0.88\% & \textbf{2.60\%} \\
\bottomrule
\end{tabular}}
\end{table}

\begin{table}[H]
\centering
\caption{Margin (paid $-$ required, per year) across assumed exit chances and prices of risk.}
\label{tab:riskgrid}
\small
\resizebox{\textwidth}{!}{\begin{tabular}{@{}lrrrrrrrrr@{}}
\toprule
\textbf{Exit chance} & \multicolumn{3}{c}{\textbf{10\%}} & \multicolumn{3}{c}{\textbf{25\%}} & \multicolumn{3}{c}{\textbf{50\%}} \\
\textbf{Price of risk} & 0.2 & 0.3 & 0.5 & 0.2 & 0.3 & 0.5 & 0.2 & 0.3 & 0.5 \\
\midrule
BUIDL (T-bills) & -0.35\% & -0.38\% & -0.44\% & -0.35\% & -0.38\% & -0.44\% & -0.35\% & -0.38\% & -0.44\% \\
syrupUSDC (secured lending) & 0.48\% & 0.34\% & 0.05\% & 0.46\% & 0.31\% & 0.03\% & 0.42\% & 0.28\% & -0.01\% \\
HLSCOPE (private credit) & 1.03\% & 0.90\% & 0.65\% & 0.96\% & 0.84\% & 0.59\% & 0.85\% & 0.73\% & 0.48\% \\
USTB (T-bills) & -0.32\% & -0.35\% & -0.41\% & -0.32\% & -0.35\% & -0.41\% & -0.32\% & -0.35\% & -0.41\% \\
USDY (T-bills) & -0.37\% & -0.40\% & -0.46\% & -0.37\% & -0.40\% & -0.46\% & -0.37\% & -0.40\% & -0.46\% \\
wYLDS (T-bill note) & -0.59\% & -0.62\% & -0.69\% & -0.59\% & -0.62\% & -0.69\% & -0.59\% & -0.62\% & -0.69\% \\
CETES (MXN T-bills) & -0.79\% & -1.55\% & -3.08\% & -0.79\% & -1.55\% & -3.08\% & -0.79\% & -1.55\% & -3.08\% \\
ACRED (private credit) & 2.70\% & 2.56\% & 2.30\% & 1.97\% & 1.84\% & 1.57\% & 0.77\% & 0.63\% & 0.36\% \\
PRIME (HELOCs) & 1.12\% & 0.99\% & 0.72\% & 1.10\% & 0.96\% & 0.70\% & 1.05\% & 0.92\% & 0.65\% \\
AUTO (auto loans) & 4.39\% & 4.23\% & 3.93\% & 4.36\% & 4.21\% & 3.91\% & 4.33\% & 4.17\% & 3.87\% \\
ONyc (reinsurance) & 4.61\% & 4.49\% & 4.26\% & 4.56\% & 4.45\% & 4.22\% & 4.49\% & 4.38\% & 4.15\% \\
reUSD (reinsurance senior) & 1.42\% & 1.31\% & 1.07\% & 1.37\% & 1.25\% & 1.02\% & 1.28\% & 1.16\% & 0.93\% \\
PST (payments credit) & 2.90\% & 2.77\% & 2.50\% & 2.87\% & 2.74\% & 2.48\% & 2.84\% & 2.71\% & 2.44\% \\
oTFY (trade finance) & 3.83\% & 3.70\% & 3.44\% & 3.81\% & 3.68\% & 3.42\% & 3.77\% & 3.64\% & 3.38\% \\
nOPAL (card receivables) & 4.92\% & 4.77\% & 4.46\% & 4.90\% & 4.75\% & 4.44\% & 4.87\% & 4.71\% & 4.41\% \\
sUSDai (GPU loans) & 5.09\% & 4.92\% & 4.60\% & 5.06\% & 4.90\% & 4.57\% & 5.02\% & 4.86\% & 4.53\% \\
USCC (crypto carry) & 2.90\% & 2.60\% & 2.02\% & 2.90\% & 2.60\% & 2.02\% & 2.90\% & 2.60\% & 2.02\% \\
\bottomrule
\end{tabular}}
\end{table}

\subsection{Sensitivity and reverse stress}
\label{sec:sensitivity}
\begin{figure}[H]
\centering
\includegraphics[width=0.9\textwidth]{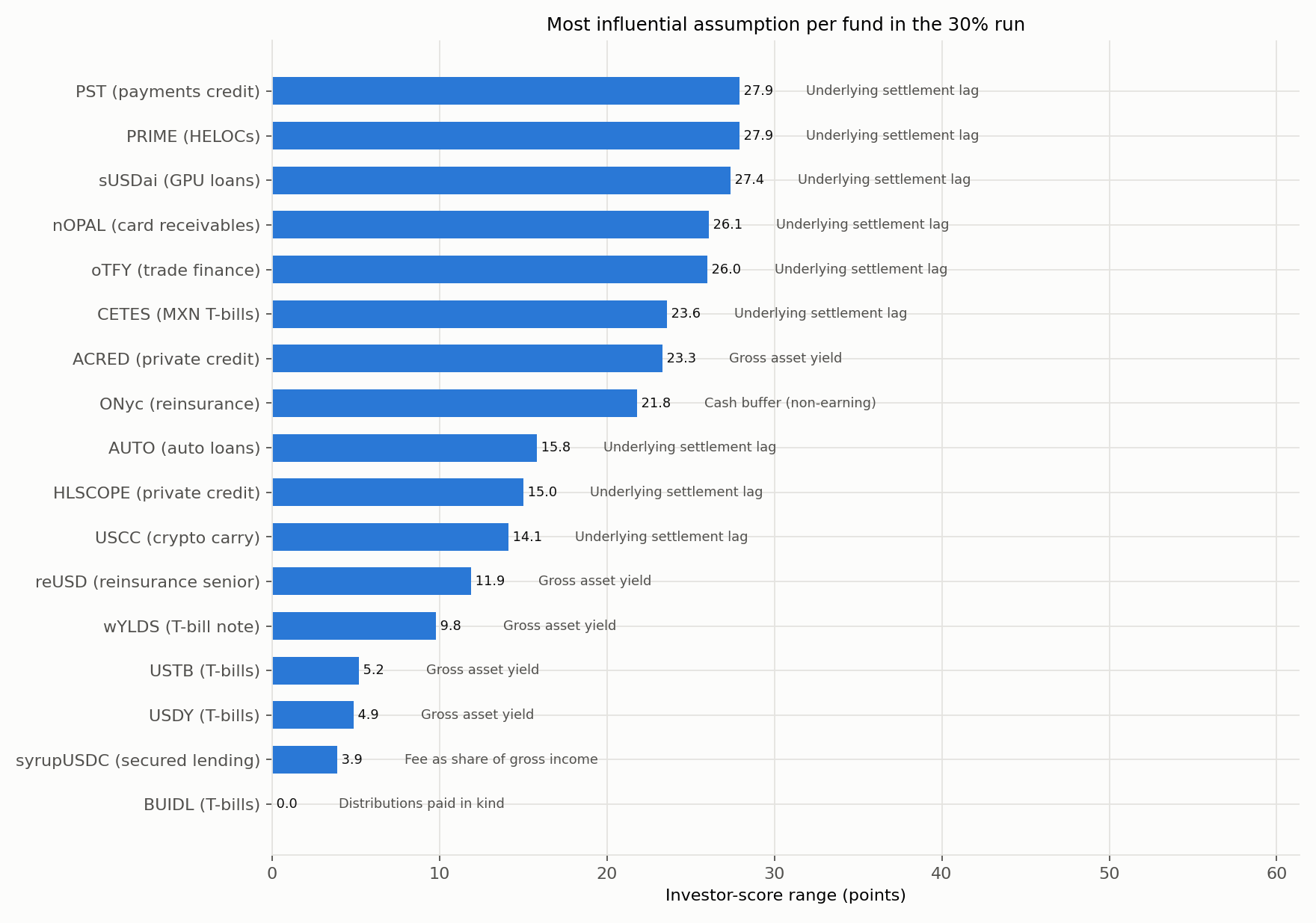}
\caption{Most influential flagged assumption per fund in the 30\% run.}
\label{fig:sens}
\end{figure}

\begin{figure}[H]
\centering
\includegraphics[width=0.85\textwidth]{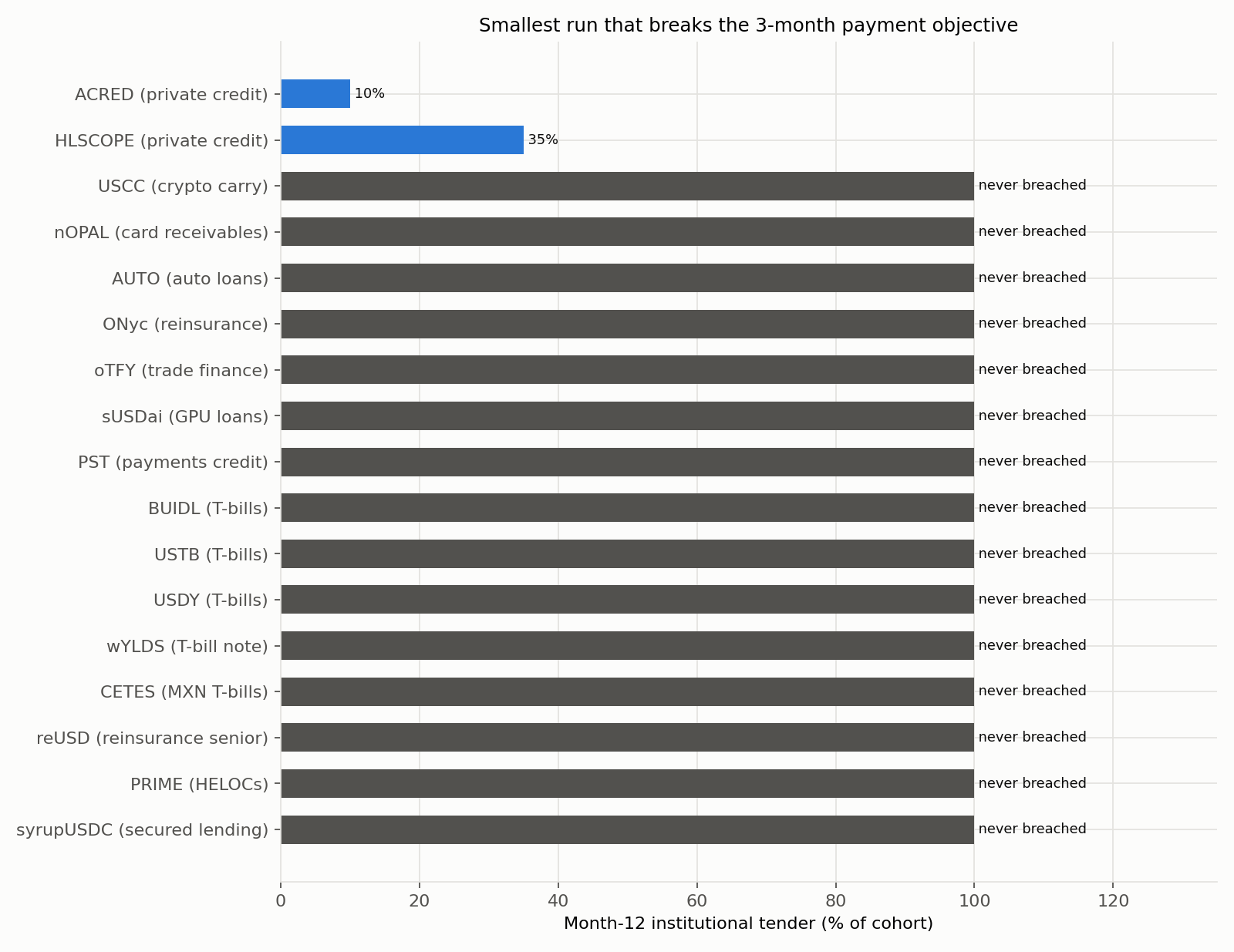}
\caption{Reverse stress: smallest Month-12 institutional tender that breaks the three-month payment objective.}
\label{fig:reverse}
\end{figure}

Every flagged assumption is swept one at a time. Table~\ref{tab:sensitivity} and Figure~\ref{fig:sens} show, for each fund, the assumption that moves its run-scenario score most; for most credit funds it is the settlement lag, the cash buffer or the gate, which are rarely disclosed. Figure~\ref{fig:reverse} shows the smallest institutional run that breaks the three-month payment objective for each fund.

\begin{table}[H]
\centering
\caption{Most influential assumption per fund in the 30\% run.}
\label{tab:sensitivity}
\small
\resizebox{\textwidth}{!}{\begin{tabular}{@{}l>{\raggedright\arraybackslash}p{6.4cm}rr@{}}
\toprule
\textbf{Fund} & \textbf{Most influential assumption (values swept)} & \textbf{Score} & \textbf{Max wait (mo)} \\
\midrule
USCC (crypto carry) & Underlying settlement lag (0 months, 1 month) & 74.6--88.7 & 0--1 \\
nOPAL (card receivables) & Underlying settlement lag (0 months, 1 month, 2 months) & 73.9--100.0 & 0--2 \\
AUTO (auto loans) & Underlying settlement lag (0 months, 1 month, 2 months) & 84.2--100.0 & 0--1 \\
ONyc (reinsurance) & Cash buffer (non-earning) (0.00\%, 10.00\%, 20.00\%) & 65.3--87.1 & 0--3 \\
oTFY (trade finance) & Underlying settlement lag (0 months, 1 month, 2 months) & 72.3--98.3 & 0--2 \\
sUSDai (GPU loans) & Underlying settlement lag (0 months, 1 month, 2 months) & 72.6--100.0 & 0--2 \\
PST (payments credit) & Underlying settlement lag (0 months, 1 month, 2 months) & 63.3--91.2 & 0--2 \\
BUIDL (T-bills) & Distributions paid in kind (0.0\%, 50.0\%, 100.0\%) & 70.0--70.0 & 0--0 \\
USTB (T-bills) & Gross asset yield (2.88\%, 3.88\%, 4.88\%) & 70.0--75.2 & 0--0 \\
USDY (T-bills) & Gross asset yield (3.18\%, 4.18\%, 5.18\%) & 70.0--74.9 & 0--0 \\
wYLDS (T-bill note) & Gross asset yield (1.96\%, 3.96\%, 5.96\%) & 70.0--79.8 & 0--0 \\
CETES (MXN T-bills) & Underlying settlement lag (0 months, 1 month) & 56.8--80.4 & 0--1 \\
reUSD (reinsurance senior) & Gross asset yield (5.96\%, 6.96\%, 7.96\%) & 45.1--57.0 & 3--3 \\
PRIME (HELOCs) & Underlying settlement lag (0 months, 1 month, 2 months) & 52.7--80.6 & 0--2 \\
HLSCOPE (private credit) & Underlying settlement lag (1 month, 2 months, 3 months, 4 months) & 43.6--58.6 & 4--6 \\
syrupUSDC (secured lending) & Fee as share of gross income (10.0\%, 15.0\%, 20.0\%) & 52.7--56.6 & 1--1 \\
ACRED (private credit) & Gross asset yield (6.50\%, 8.50\%, 10.50\%) & 37.2--60.5 & 17--17 \\
\bottomrule
\end{tabular}}
\end{table}

\subsection{Sponsor economics}
Table~\ref{tab:sponsor} reports each sponsor's break-even AUM against the fund's documented size under an assumed standalone cost base. Large funds such as BUIDL, USDY and PRIME sit far above break-even; small or young funds do not, which matters for investors because a sponsor that cannot cover its costs may close or change terms.

\begin{table}[H]
\centering
\caption{Sponsor economics at documented AUM (fixed costs are an assumption).}
\label{tab:sponsor}
\small
\resizebox{\textwidth}{!}{\begin{tabular}{@{}lrrrr@{}}
\toprule
\textbf{Fund} & \textbf{Break-even AUM} & \textbf{Documented AUM} & \textbf{Headroom} & \textbf{Sponsor viability} \\
\midrule
BUIDL (T-bills) & \$131.2M & \$2,160.0M & 16.5$\times$ & 100 \\
syrupUSDC (secured lending) & \$26.6M & \$958.8M & 36.1$\times$ & 100 \\
HLSCOPE (private credit) & \$55.3M & \$4.2M & 0.1$\times$ & 0 \\
USTB (T-bills) & \$700.0M & \$504.0M & 0.7$\times$ & 43 \\
USDY (T-bills) & \$55.3M & \$2,380.0M & 43.1$\times$ & 100 \\
wYLDS (T-bill note) & \$55.3M & \$485.0M & 8.8$\times$ & 97 \\
CETES (MXN T-bills) & \$55.3M & \$4.3M & 0.1$\times$ & 0 \\
ACRED (private credit) & \$55.3M & \$95.0M & 1.7$\times$ & 62 \\
PRIME (HELOCs) & \$55.3M & \$579.0M & 10.5$\times$ & 100 \\
AUTO (auto loans) & \$55.3M & \$103.0M & 1.9$\times$ & 64 \\
ONyc (reinsurance) & \$7.7M & \$301.0M & 39.2$\times$ & 100 \\
reUSD (reinsurance senior) & \$55.3M & \$364.0M & 6.6$\times$ & 91 \\
PST (payments credit) & \$55.3M & \$400.0M & 7.2$\times$ & 93 \\
oTFY (trade finance) & \$11.5M & \$29.7M & 2.6$\times$ & 71 \\
nOPAL (card receivables) & \$55.3M & \$117.0M & 2.1$\times$ & 66 \\
sUSDai (GPU loans) & \$55.3M & n/a & 0.5$\times$ & 33 \\
USCC (crypto carry) & \$33.3M & \$110.0M & 3.3$\times$ & 76 \\
\bottomrule
\end{tabular}}
\end{table}

\section{Discussion}

Four conclusions follow. First, tokenisation moves the cost of illiquid assets into queue time and secondary discounts; it does not remove it, and the size of that cost depends on redemption terms that smaller issuers often do not publish. Second, looping turns part of a fund's investor base into leveraged holders who can be forced out together; the damage is largest where assets settle slowly, so the same looped share is far more dangerous in reinsurance or private credit than in short-dated loans. Third, the high-yield credit tokens rank well and appear to pay generously for their risks, but that conclusion depends on credit-loss assumptions that are mild relative to these asset classes' history, and it should be treated as provisional. Fourth, sponsor viability and investor value point in different directions and should be reported separately.

The strongest counterargument is that any score is a value judgement, and that a model calibrated to recent yields will favour whatever has paid most recently. We address the first with rank probabilities under random weights and scales, and the second only partly: the crypto basis fund's recent yield is far above its seven-day rate, and the credit funds' yields embed loss expectations our scenarios do not. Evidence that would change our conclusions includes asset-class loss histories for each fund, actual gate and notice terms for the smaller issuers, observed redemption times in stress, and on-chain data on how looped positions behaved in past drawdowns.

\section{Limitations}

Fund terms are as of \CalibrationDate{} and many come from aggregator pages rather than offering documents; every term without a public source is flagged and swept. Investor behaviour, credit-loss sensitivities, stress shocks and scenario probabilities are synthetic. Expected credit losses come only from scenario write-downs and are likely understated for consumer, card, GPU-backed and emerging-market credit. Looped shares are measured on Kamino only and the model omits liquidation cascades through DEX pools. Monthly time steps cannot separate same-day from end-of-month payment. Forced-sale haircuts are linear, and the secondary price is modelled rather than observed.

\section*{Disclosures}
\textbf{Conflicts of interest.} The authors develop the TokenLab framework used in this study and provide tokenomics advisory services through The Tesseract Academy. The authors have no business or financial relationship with the issuers or venues discussed. \textbf{Not advice.} This paper describes model outputs for stylised versions of public fund structures. It is not investment, legal or tax advice, and its scores are not credit ratings. \textbf{Data and code availability.} The model, configurations, the calibration script and the on-chain extraction method are in the TokenLab repository \cite{tokenlab2026}; every number in this paper is generated from the result bundle, whose files are listed with SHA-256 hashes in \texttt{manifest.json}.

\appendix
\section{Revision Note}
An earlier version of this study compared three funds (BUIDL, syrupUSDC and HLSCOPE). This version extends it to \NumFunds{} funds drawn from Kamino and Loopscale on-chain data, adds a looped-holder cohort and a looping-unwind scenario, and reports risk compensation for every fund. A still earlier draft reported a calm-versus-run ``regime reversal'' that came from scoring defects and stale terms; those defects were corrected before either version.

\end{document}